\documentclass[letterpaper,twocolumn,10pt]{article}
\usepackage{usenix2019_v3}
\usepackage{graphicx,booktabs,amsmath,amssymb,tikz,enumitem,pifont,xspace,algorithm,algpseudocode}
\usepackage[table]{xcolor}
\usepackage{colortbl}
\usetikzlibrary{arrows.meta,positioning,fit,backgrounds,calc,decorations.pathreplacing}

\newcommand{\ourmethod}{\textsc{AgentFS}\xspace}

\begin{document}
\date{}
\title{\Large \bf \ourmethod: Rethinking MicroVM Sandbox Filesystems\\for Stateful AI Agents}
\author{
{\rm Yifan Zhang}$^{1}$, {\rm Xinkui Zhao}$^{1}$, {\rm Hengxuan Lou}$^{1}$, {\rm Siying Sun}$^{1}$, {\rm Xiaoyi Li}$^{1}$,\\
{\rm Ruixin Huang}$^{1}$, {\rm Naibo Wang}$^{1}$, {\rm Chang Liu}$^{1}$, {\rm Guanjie Cheng}$^{1}$,\\
{\rm Yanbin Wang}$^{2}$, {\rm Min Chen}$^{2}$\\[0.4em]
\normalsize $^{1}$Zhejiang University \qquad $^{2}$Huawei Technologies Co., Ltd\\[0.2em]
\small \texttt{\{12451018, zhaoxinkui, 12560049, 12351020, 12521309, wangnaibo, chang.liu, chengguanjie\}@zju.edu.cn}\\
\small \texttt{ruixinhuang1@gmail.com} \quad \texttt{\{wangyanbin1, chenmin148\}@huawei.com}
}
\maketitle

\begin{abstract}
Stateful AI-agent workloads repeatedly create, branch, checkpoint, and restore MicroVM sandboxes.
Unlike long-lived services, they combine high-concurrency OCI admission with frequent small state changes and live rollback of coupled process and filesystem state.
The same environment crosses four representations: OCI layers for admission, a guest filesystem for execution, a delta for checkpointing, and a VM or sandbox snapshot for recovery.
Existing stacks optimize these stages independently, so crossing a boundary can lose coupled state or repeatedly materialize and serialize it.

We present \ourmethod, a host-userspace sandbox filesystem for unmodified KVM MicroVMs.
\ourmethod decouples a shared, immutable image substrate from a flat, per-sandbox version DAG: a flattened content-addressed namespace and single-flight layer store accelerate admission, while a 4\,KiB copy-on-write journal with single-barrier and per-shard group-committed durability seals filesystem deltas alongside process-state references.
Split FUSE generation semantics, selective read-only handle preservation, and immutable-base caching enable live hot-switch rollback and stall-free reclamation over standard \texttt{virtiofs} without guest kernel modules.

Under production-scale live KVM configurations across six AI-agent benchmarks, \ourmethod improves 100{,}000-sandbox admission throughput by 1.59--1{,}380$\times$, durable snapshots by 1.3--73$\times$, and durable rollback by 14.8--300$\times$ over existing baselines while maintaining crash consistency across 1{,}200/1{,}200 \texttt{SIGKILL} trials. These gains cut state-management overhead by 20$\times$ ($<$3\% of wall time) on coding-agent search (MCTS) and by 1.9--13.1$\times$ on cluster-scale GRPO RL rollouts.
\end{abstract}

\section{Introduction}\label{sec:intro}

Agentic applications built on large language models (LLMs) repeatedly plan, invoke tools such as shells, code interpreters, and test suites, and mutate their working environment over long-horizon tasks~\cite{jimenez2024swebench,schick2023toolformer,yao2023react}.
Because these actions are both untrusted and stateful, production platforms isolate each task inside a hardware-virtualized KVM MicroVM~\cite{cloudhypervisor,agache2020firecracker,kuasar}.
Unlike long-lived service containers, an agent sandbox is continuously created, branched, checkpointed, rolled back, and resumed during training and inference.
Yet beneath these MicroVMs, existing platforms still rely on storage stacks built for linear execution: \texttt{containerd} unpacks Open Container Initiative (OCI) tarballs into POSIX trees, \texttt{OverlayFS} stacks read-only lower directories beneath a mutable upper layer, and \texttt{virtiofsd} translates guest FUSE requests back into host VFS syscalls.

This mismatch creates high-frequency state conversion across the sandbox lifecycle: the same environment repeatedly crosses OCI layers, a writable guest filesystem, checkpoint deltas, and restored sandbox versions coupled with process state.
Conventional stacks treat each transition as a disconnected unpacking, copy-up, serialization, or reboot step, exposing three structural limits (\S\ref{sec:motivation}):
(1)~\emph{OCI admission is dominated by redundant POSIX tree materialization} rather than MicroVM boot;
(2)~\emph{sparse agent edits suffer from write amplification and concurrent durability contention} under host filesystem journal locks; and
(3)~\emph{layer-based histories couple lookup latency to version depth and require expensive tree reconstruction on rollback}, without preserving live guest execution state.

We present \ourmethod, a host-userspace sandbox filesystem that unifies the full agent sandbox lifecycle over unmodified KVM MicroVMs.
Our central thesis is to decouple a shared, immutable image substrate from a flat, per-sandbox version DAG.
During admission, a builder flattens OCI layers into a memory-mappable content-addressed namespace (\texttt{AGFSBIN1}) backed by a single-flight shared layer store, eliminating host POSIX tree materialization.
During execution and versioning, concurrent sandboxes share the immutable base in memory while streaming sparse 4\,KiB edits into pre-zeroed copy-on-write journals; single-\texttt{fdatasync} commits, off-path batch metadata publication, per-shard group-commit WALs, and pre-zeroed spare segments keep durability and branch rotation off the critical path while sealing filesystem deltas atomically alongside process-state references.
During rollback and reclamation, split FUSE generation semantics, selective read-only handle preservation, and immutable-base caching enable live hot-switching and stall-free whole-segment online garbage collection purely over standard upstream \texttt{virtiofs}---requiring zero guest kernel patches and deploying unchanged across stock Linux kernels, CPU architectures, and VMMs.

We implemented \ourmethod in Rust and Go and evaluated it across six cross-domain AI-agent benchmarks on live KVM MicroVMs (\S\ref{sec:eval}).
Under production-scale configurations, \ourmethod improves 100k-sandbox admission throughput by 1.59--1,380$\times$, durable snapshots by 1.3--73$\times$, and durable rollback by 14.8--300$\times$ over existing baselines while passing 1,200/1,200 \texttt{SIGKILL} crash trials with zero corruption; end-to-end, it cuts coding-agent search (MCTS) state overhead by 20$\times$ ($<$3\% of wall time) and speeds up cluster-scale GRPO RL rollouts by 1.9--13.1$\times$.

\paragraph{Contributions.}
This paper makes three contributions:
\begin{itemize}[leftmargin=*,itemsep=1pt,topsep=2pt]
  \item An empirical characterization of stateful AI-agent sandbox lifecycles identifying three structural bottlenecks across admission, durable checkpointing, and version-depth scaling (\S\ref{sec:motivation}).
  \item The design and implementation of \ourmethod, a unified host-userspace filesystem supporting content-addressed admission, single-barrier/group-committed CoW versioning, coupled process state, live hot-switch rollback, and stall-free reclamation over unmodified KVM guests (\S\ref{sec:design}).
  \item A production-scale evaluation demonstrating multi-fold to orders-of-magnitude gains across admission, checkpointing, rollback, and end-to-end MCTS and GRPO RL workloads (\S\ref{sec:eval}).
\end{itemize}

\section{Background and Motivation}\label{sec:motivation}

\begin{figure*}[t]
  \centering
  \includegraphics[width=\textwidth]{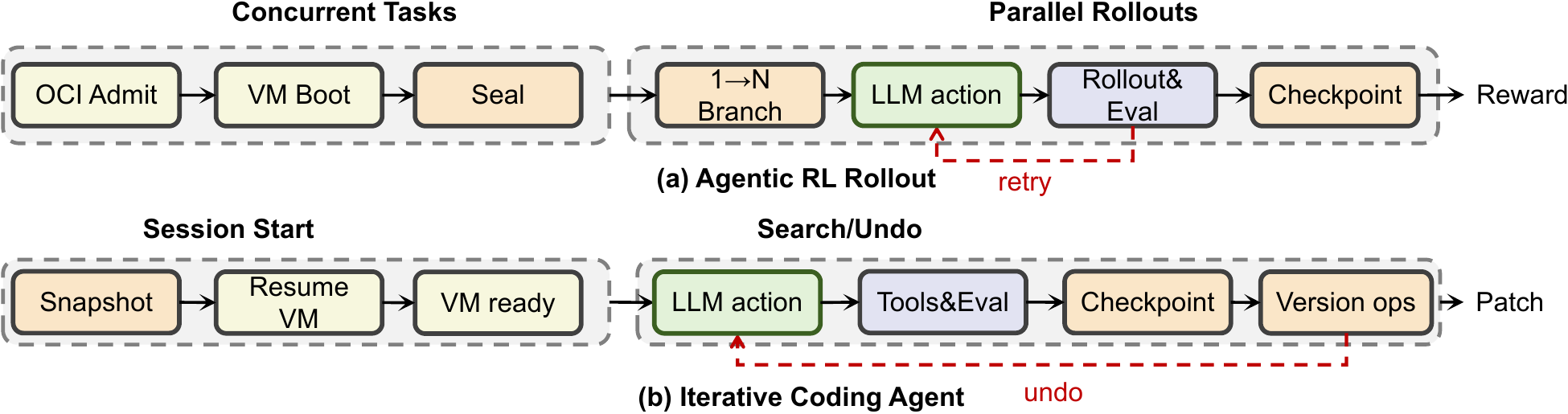}
  \caption{Two stateful agent lifecycles. Parallel RL rollouts repeatedly admit, branch, evaluate, and checkpoint sandboxes; iterative coding sessions repeatedly act, observe, checkpoint, and roll back. Dashed arrows denote retry and undo paths.}
  \label{fig:lifecycle}
\end{figure*}

\subsection{Complementary Lifecycles of Stateful AI-Agent Sandboxes}\label{sec:bg-lifecycles}

Unlike stateless services that boot once and serve linear requests, an AI-agent sandbox is a stateful object repeatedly materialized, branched, checkpointed, and restored (Figure~\ref{fig:lifecycle}), placing state transitions directly on the critical path: slow admission, checkpointing, or rollback stalls GPU training clusters waiting between RL rollout waves and leaves GPU-backed LLM inference engines idle awaiting the next tool observation or search branch.

\paragraph{(a) Agentic RL workflow (parallel rollouts).}
Agentic RL combines bursty admission of heterogeneous environments with concurrent trajectories and cross-iteration state retention.
Sandman and DSec report 11,858 and over 380K concurrent sandboxes~\cite{yan2026sandman,huang2026dsec}; Kimi K3 reports 51.2M sandbox creations across 1.51M images with incremental checkpoints, pause/resume, and live forks~\cite{kimi2026k3}.
Environment preparation can materially stall training: WeEnv attributes 28.9\%--53.4\% of iteration time to initialization under baseline backends~\cite{yu2026weenv}.

\paragraph{(b) Iterative coding-agent workflow.}
Coding sessions retain frequent recovery points for exploration and undo: Claude Code checkpoints every user turn (retaining up to 100 snapshots)~\cite{claudecode_checkpointing}, Replit checkpoints development milestones~\cite{replit_checkpoints}, and E2B captures both filesystem and memory state for recovery and parallel branching~\cite{e2b_snapshots}.

\subsection{Filesystem Substrate and State Transitions}\label{sec:bg-filesystem}

A conventional KVM sandbox composes disconnected storage layers~\cite{kuasar}: \texttt{containerd} unpacks compressed OCI layers into host POSIX directories, a per-sandbox Linux \texttt{OverlayFS} stacks read-only \texttt{lowerdir}s beneath a writable \texttt{upperdir}, and guest VFS calls cross \texttt{virtiofs} and a host FUSE daemon back into the host VFS.
While effective for long-lived linear containers, this stack imposes a separate materialization boundary on every agent transition: admission unpacks shared layers into POSIX trees; the first write triggers whole-file OverlayFS copy-up; durable checkpoints reserialize or clone the upper tree (\texttt{tar}, Btrfs, or XFS reflinks); rollback reconstructs trees, restacks mounts, or reboots the VM; and process memory is managed separately via VM snapshots or CRIU.
Without a shared object identity or ancestry across these representations, every transition repeats work already done at the previous stage.

\subsection{Empirical Laws of Existing Sandbox Stacks}\label{sec:mot-empirical}

To quantify why production MicroVM storage stacks (\texttt{containerd}+OverlayFS+\texttt{virtiofs}) and kernel-patched designs break down under agent lifecycles, we conduct an empirical study over real workloads (\texttt{nebius/SWE-rebench}~\cite{swerebench} and 510 multi-benchmark Docker Hub manifests) on Kuasar, Firecracker, and DeltaBox primitives.

\begin{figure}[t]
  \centering
  \includegraphics[width=\linewidth]{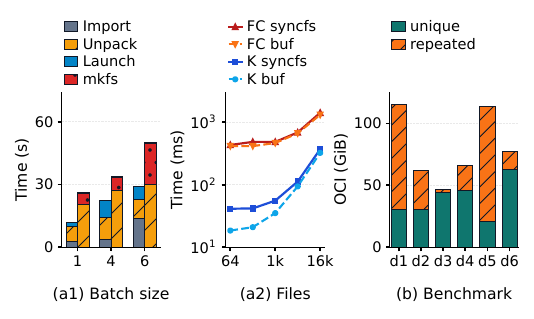}
  \caption{OCI admission costs and layer reuse (Testbed~A NVMe, \S\ref{sec:eval-setup}). (a1)~Cold admission: left/right bars show Kuasar virtiofs (K) / local Firecracker ext4 (FC). (a2)~Tree application of a fixed 64\,MiB payload: buffered (buf) or followed by \texttt{syncfs}. (b)~Unique/repeated compressed bytes across three coding and three non-SWE agent benchmarks: d1--d6 denote \texttt{SWE-bench Verified}, \texttt{Multi-SWE-bench}, \texttt{R2E-Gym}, \texttt{Terminal-Bench}, \texttt{MLAgentBench}, and \texttt{CyBench}, respectively.}
  \label{fig:motivation}
\end{figure}

\paragraph{Observation 1: Filesystem materialization dominates cold sandbox admission, and repeats substantial shared work.}
Figure~\ref{fig:motivation}(a1) decomposes cold admission on native Kuasar and a block-image Firecracker path: VM launch is minor, whereas OCI import and POSIX-tree materialization consume 74.6--84.6\% of Kuasar admission and \texttt{umoci unpack}+\texttt{mkfs.ext4} consume 99.1--99.5\% of Firecracker's path.
The bottleneck thus tracks image materialization rather than the VMM or \texttt{virtiofs}.
Figure~\ref{fig:motivation}(a2) isolates why: holding payload size fixed at 64\,MiB, raising file count from 64 to 16,384 slows buffered tree application by 17.5$\times$ under \texttt{containerd} and 3.2$\times$ under \texttt{umoci}---cost is dominated by inode/dentry allocation rather than byte throughput.
Moreover, Figure~\ref{fig:motivation}(b) shows substantial cross-image redundancy spanning both coding and non-SWE agent suites: 73.5\% of compressed bytes repeat in \texttt{SWE-bench Verified}~\cite{swebench_verified}, 50.8\% in polyglot \texttt{Multi-SWE-bench}~\cite{zan2025multiswebench}, 82.0\% in heavy PyTorch/SciPy \texttt{MLAgentBench} bases, and 18--30\% in \texttt{CyBench}/\texttt{Terminal-Bench} (with squashed \texttt{R2E-Gym}~\cite{jain2025r2e} at 4.6\% as the non-deduplicable boundary).
Admission must therefore bypass per-sandbox POSIX materialization while deduplicating shared immutable layers.

\begin{figure}[t]
  \centering
  \includegraphics[width=\linewidth]{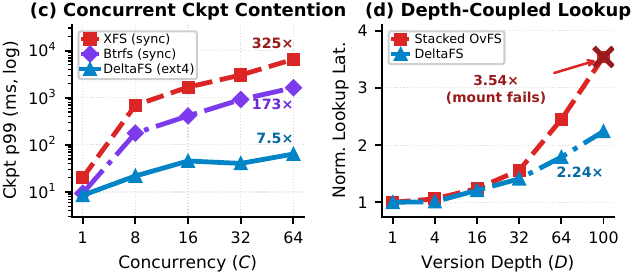}
  \caption{Concurrent checkpoint contention and history-depth costs. (a)~Durable checkpoint \texttt{p99} tail latency across concurrent sandboxes ($C=1\text{--}64$, 1\,MiB/turn) for \texttt{DeltaFS} (\texttt{ext4+fsync}), Btrfs snapshots, and XFS reflinks. (b)~Normalized 600-file \texttt{stat} lookup latency across stacked version depth $D=1\text{--}100$ for Stacked OverlayFS and kernel-patched \texttt{DeltaFS}.}
  \label{fig:mot-obs23}
\end{figure}

\paragraph{Observation 2: Agent updates are highly sparse, yet crash durability and concurrency collapse existing checkpointing stacks.}
Across 200 real \texttt{SWE-rebench} tasks, the median code patch modifies only 3.92\,KiB, and a full \texttt{pytest} turn dirties just 0.14\% of the rootfs.
Despite this sparsity, existing stacks break down along two coupled axes: first, \emph{write amplification}---OverlayFS amplifies single-block edits into whole-file copy-ups, and \texttt{OverlayFS-tar} degrades 81$\times$ (3.2 $\rightarrow$ 263\,ms) as dirty trees accumulate; second, \emph{concurrent durability contention} (Figure~\ref{fig:mot-obs23}(a))---unless crash durability is sacrificed via volatile \texttt{tmpfs}, per-sandbox directory and metadata \texttt{fsync}s serialize on host filesystem journal locks as concurrency grows ($C=1\text{--}64$), inflating \texttt{p99} tail latency by 7.5$\times$ on kernel-patched \texttt{DeltaFS} (8.5 $\rightarrow$ 64\,ms), 173$\times$ on Btrfs (9.4\,ms $\rightarrow$ 1.6\,s), and 325$\times$ on XFS reflink (20\,ms $\rightarrow$ 6.5\,s), while CRIU process serialization compounds this by another 12--155\,ms.
Checkpointing therefore requires sparse block-level CoW journaling, single-barrier \texttt{fdatasync} with off-path/group-committed metadata (\S\ref{sec:design-journal}), and in-VM CoW process coupling (\S\ref{sec:design-coupled}).

\paragraph{Observation 3: Layer-based histories make filesystem access depend on version depth.}
Freezing each upper directory into a new read-only layer makes checkpoint insertion cheap, but couples ordinary execution to history depth.
Figure~\ref{fig:mot-obs23}(b) shows 600-file \texttt{stat} lookup latency degrading by 3.54$\times$ on Stacked OverlayFS (which also hits Linux's 4\,KiB \texttt{mount(2)} option limit at $D\approx 100$) and by 2.24$\times$ even on kernel-patched \texttt{DeltaFS} due to ancestry traversal.
Furthermore, switching logical views beneath a live VM must preserve surviving read-only descriptors and demand-paged \texttt{mmap} regions to avoid guest \texttt{EIO} or \texttt{SIGBUS}.
Versioning must therefore decouple lookup cost from history depth and switch logical views in place while preserving live-process semantics (\S\ref{sec:design-hotswitch}).

\subsection{Design Implications}\label{sec:mot-implications}

Observations~1--3 stem from one root cause: \emph{each lifecycle transition repeatedly re-derives, copies, serializes, or traverses state that already exists}.
Optimizing a single stage merely shifts redundant conversion to the next boundary.
An agent sandbox filesystem should therefore represent immutable image content once, version sparse mutable deltas atomically alongside process-state references, and switch logical views in place over a single version DAG.

\section{\ourmethod Design}\label{sec:design}

\begin{figure}[t]
  \centering
  \includegraphics[width=\columnwidth]{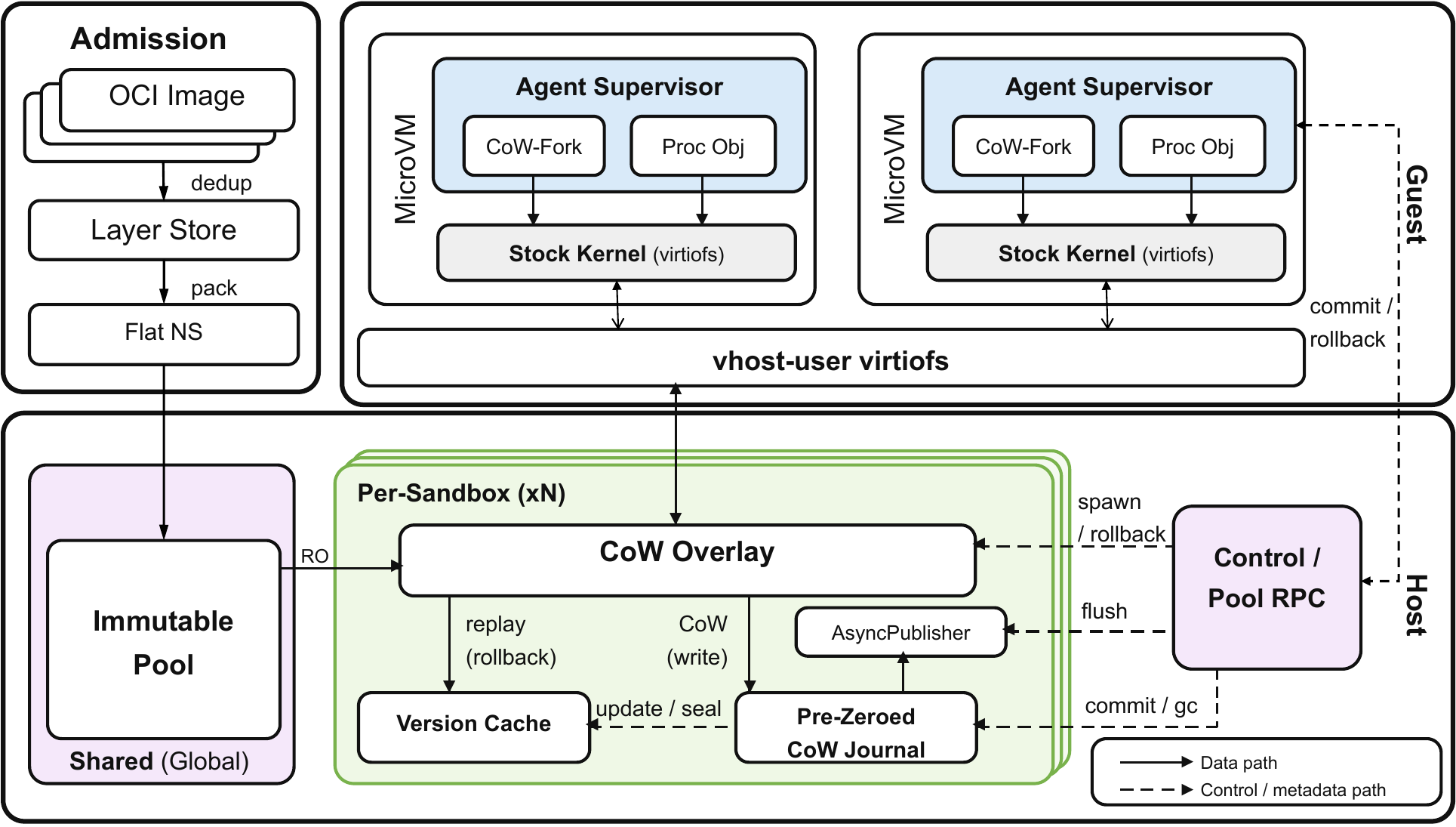}
  \caption{\ourmethod end-to-end architecture across admission, host userspace runtime, and unmodified KVM MicroVM guests. A shared immutable object substrate and a per-sandbox epoch-versioned CoW journal unify the full sandbox lifecycle in host userspace over standard \texttt{virtiofs} with zero guest kernel modules.}
  \label{fig:arch}
\end{figure}

In light of Observations~1--3, we design \ourmethod, a host-userspace sandbox filesystem for unmodified KVM MicroVMs built on one core abstraction: \emph{decoupling a shared, immutable image substrate from a flat, per-sandbox version DAG} (Figure~\ref{fig:arch}).
Because an OCI base is read-only under copy-on-write and agent turns mutate only a tiny fraction of it, \ourmethod ingests and deduplicates base content once and exposes five lifecycle primitives over this DAG: \texttt{admit(oci) -> BaseImage} flattens an OCI image into a memory-mappable binary namespace backed by shared packs (\S\ref{sec:design-admission}); \texttt{spawn(base | ver) -> Sandbox} creates a live sandbox or $1{\rightarrow}N$ branch in $O(1)$ time over the shared base; \texttt{commit(sb, ver, proc\_ref) -> Version} durably seals dirty filesystem deltas and optional process-state references as an immutable DAG node (\S\ref{sec:design-journal}, \S\ref{sec:design-coupled}); \texttt{rollback(sb, ver)} hot-switches a live sandbox in place without rebooting (\S\ref{sec:design-hotswitch}); and \texttt{gc(keep\_roots)} reclaims unreachable branches online without stalling active I/O (\S\ref{sec:gc}).

\subsection{Image Admission}\label{sec:design-admission}

Observation~1 shows that cold admission is bottlenecked not by byte throughput, but by host POSIX metadata creation and redundant unpacking of shared OCI layers.
Rather than materializing each image into a host directory tree via \texttt{containerd}, \texttt{admit()} ingests OCI tarballs directly into a compact, content-addressed object substrate in userspace.

\paragraph{Flattening layers into a binary namespace.}
Resolving OCI layer overwrites, whiteouts, and path lookups at runtime forces every guest access to pay host VFS and multi-layer traversal costs.
\ourmethod eliminates this overhead by resolving all layer semantics once during ingestion, transforming an arbitrary stack of OCI layers into a single memory-mappable binary index (\texttt{AGFSBIN1}) backed by aligned flat pack files.
Concretely, the builder streams each compressed OCI layer through SIMD-accelerated decompression (preserving full SHA-256 verification of the compressed layer blob) into one aligned pack file suitable for direct \texttt{pread}, while recording file metadata, OCI whiteouts and opaque directory markers, hardlinks, symlinks, extended attributes, and byte-run extents in a compact binary per-layer index.
Once all layers of an image are indexed, the builder resolves overwrites, whiteouts, and hardlink targets purely in memory and emits \texttt{AGFSBIN1}, which packs four contiguous tables: a deduplicated path/string table, a sorted flat directory-entry table, a flat inode metadata table, and an extent-run table mapping each file's byte ranges to \texttt{(pack\_id, offset, length)} tuples.
Because every pathname and extent run is pre-flattened at admission time, runtime lookups are $O(1)$ in layer count regardless of whether the source OCI image had 5 or 50 layers, bypassing host VFS materialization entirely.

\paragraph{Deduplicating shared layers across concurrent admissions.}
In heterogeneous agent cohorts, concurrent sandboxes frequently share base and dependency layers (Observation~1), so unpacking layers per sandbox wastes CPU and storage bandwidth while naive shared caches suffer from thundering-herd races.
\ourmethod therefore indexes unpacked packs globally by layer blob digest in a shared layer store and coordinates concurrent admissions via a two-path protocol:
\begin{enumerate}[leftmargin=*,itemsep=1pt,topsep=2pt]
  \item \textbf{Lock-free warm fast path:} If both the pack file and its metadata index already exist (published atomically via temporary file + \texttt{rename}), the builder reads the index directly with zero locking and zero decompression.
  \item \textbf{Cross-process single-flight coalescing:} On a cold miss, the builder acquires a per-digest advisory file lock, re-checks presence (double-checked locking), unpacks the layer once if still absent, atomically publishes both artifacts, and releases the lock. Peers waiting on the same digest immediately coalesce onto the published pack.
\end{enumerate}
During \texttt{AGFSBIN1} assembly, per-image layer indices are remapped to shared pack paths so concurrent sandboxes safely share read-only pack descriptors, and overwrite hole-punching is disabled on shared packs to preserve reference integrity.

\subsection{Durable Versioning}\label{sec:design-journal}

Observation~2 reveals two requirements for agent checkpointing: deltas must match the physical sparsity of small edits rather than triggering whole-file copy-up, and durability must avoid multi-\texttt{fsync} metadata contention under concurrency.
\ourmethod satisfies both by serving every sandbox from a shared immutable base paired with a flat, append-only copy-on-write (CoW) journal.

\begin{figure}[t]
  \centering
  \includegraphics[width=\columnwidth]{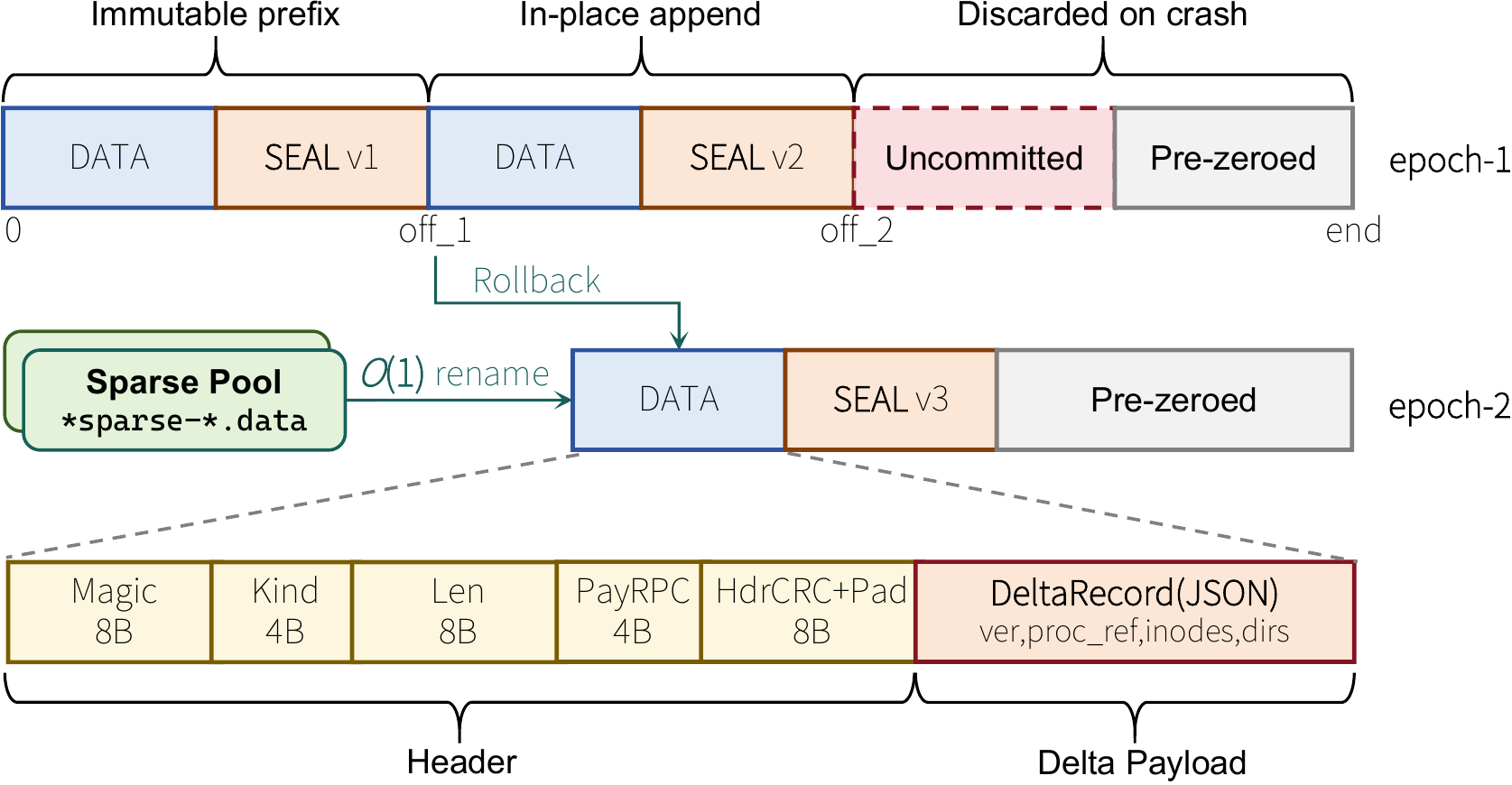}
  \caption{On-disk CoW journal layout (pre-zeroed epoch segments reused in-place up to 1\,GiB), 32-byte double-CRC32 version-seal framing, and $O(1)$ branch rotation via \texttt{SpareSegmentPool} on rollback.}
  \label{fig:journal-layout}
\end{figure}

\paragraph{Shared immutable base and sparse 4\,KiB CoW.}
Cloning base metadata per sandbox wastes host memory during $1{\rightarrow}N$ fan-out, while file-level copy-up amplifies single-block edits into full-file copies.
At runtime, the host pool daemon parses each unique \texttt{AGFSBIN1} once into a reference-counted, immutable base image holding pre-opened pack descriptors and flattened inode/directory tables; \texttt{spawn()} merely increments this reference count and allocates an empty sparse overlay, incurring $O(1)$ host memory and zero base duplication.
Guest writes are intercepted at 4\,KiB chunk granularity inside a per-sandbox in-memory overlay that tracks sparse 4\,KiB chunk pointers alongside optional contiguous private extents for bulk writes and process-state blobs.
Unmodified blocks read directly from the base image, while mutated blocks append as data records to a per-sandbox pre-zeroed journal segment (\texttt{epoch-XXXXXX.data}; Figure~\ref{fig:journal-layout}).
Every journal record carries a 32-byte double-CRC32 header containing a magic tag, record kind (data, state, or version seal), payload length, payload IEEE CRC32, and header IEEE CRC32.
When sealing sequential version $v_k$, \ourmethod marks the prefix \texttt{[0..off\_k)} permanently immutable for any descendant branch and advances in-place into the already pre-zeroed tail of the same segment (rotating only at the 1\,GiB segment cap), eliminating per-commit file creation overhead.

\begin{figure}[t]
  \centering
  \includegraphics[width=\columnwidth]{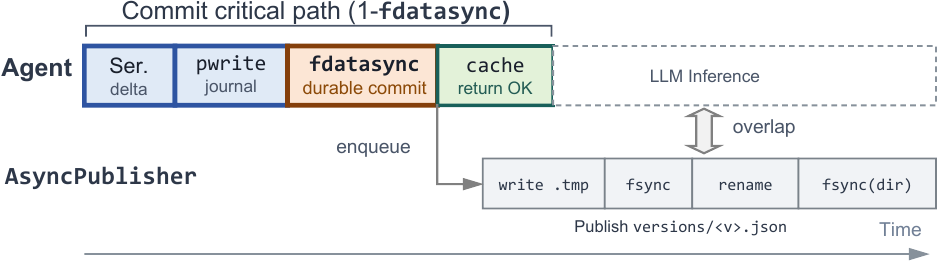}
  \caption{\ourmethod 1-\texttt{fdatasync} commit critical path versus off-path batch-coalesced metadata publication (\texttt{AsyncPublisher}) and CRC32-verified crash recovery.}
  \label{fig:commit-recovery}
\end{figure}

\paragraph{Single-barrier commits with asynchronous metadata publication.}
Even when dirty deltas are only a few kilobytes, synchronous directory updates and per-checkpoint metadata \texttt{fsync}s serialize concurrent sandboxes on host \texttt{ext4/jbd2} journal locks (Observation~2).
\ourmethod therefore isolates \texttt{commit()} on the common inline 4\,KiB CoW and metadata path to a single data flush on the critical path (Figure~\ref{fig:commit-recovery}):
(1)~serialize only the dirty overlay delta (version metadata, parent pointer, optional \texttt{proc\_state\_ref}, generation, and modified/deleted inode and directory entries);
(2)~\texttt{pwrite} the double-CRC32 header and delta payload into the active segment;
(3)~issue \emph{one \texttt{fdatasync()}} on the journal file---the sole atomic durable commit point; and
(4)~insert the immutable version descriptor into the in-memory version cache and return \texttt{OK}.
When an optional out-of-band contiguous private extent file is created for large bulk writes or oversized process-state blobs that exceed the inline journal threshold, \ourmethod enforces strict write-before-seal barrier ordering: the private extent file is \texttt{fdatasync()}'d (and its parent directory synced upon creation) \emph{before} the version-seal record referencing it is appended and \texttt{fdatasync()}'d in the journal segment.
Thus, the journal's \texttt{fdatasync()} remains the single atomic commit point: a crash before the journal seal leaves at most an unreferenced orphan extent reclaimed by GC, whereas any sealed version is guaranteed to reference only already-durable extents.

Human-readable descriptors (\texttt{versions/<name>.json}) are offloaded to an ordered background \texttt{AsyncPublisher} thread overlapping with agent think time.
Under concurrent checkpoint bursts, \texttt{AsyncPublisher} performs bounded batch coalescing (draining up to 64 ready descriptors without blocking, applying last-writer-wins path deduplication), stages temporary files with parallel writeback, atomically \texttt{rename()}s all targets, and commits the entire batch with a \emph{single} \texttt{fsync(versions\_dir)}.
This eliminates background host-journal metadata contention under concurrency while adding zero wait latency to single commits.

\paragraph{Per-shard leader-follower group-commit WAL (\texttt{ShardGroupWal}).}
Under bursty high-concurrency sandbox admissions ($B \ge 128$), issuing an independent \texttt{fdatasync()} (and lazy per-sandbox segment pre-zeroing) per sandbox still saturates shared block/RAID journal queues.
Each runtime shard therefore maintains a pre-zeroed, append-only shared WAL (\texttt{shard-wal.data}) for metadata-only commits such as initial task admission seals.
Concurrent writers atomically reserve monotonic offsets, \texttt{pwrite} their double-CRC32 version-seal records (tagged with \texttt{sandbox\_id}) without holding the WAL lock, and join a leader-follower barrier.
To prevent out-of-order write holes on crash, the group-commit leader advances the flush boundary strictly up to the \emph{contiguous written watermark}---waiting for all in-flight \texttt{pwrite}s at or below the target offset to complete before issuing a single \texttt{fdatasync()}---while followers sleep on a condition variable.
This collapses $B$ concurrent durability barriers into at most one per shard while preserving hole-free, per-record CRC32 durability (\S\ref{sec:eval-admission}).

\paragraph{Self-contained crash recovery and durable WAL handoff.}
Because asynchronous metadata publication may lag behind a host crash or \texttt{SIGKILL}, commit durability never depends on \texttt{AsyncPublisher} completing while the corresponding log segment remains live: embedding version metadata and \texttt{proc\_state\_ref} inside the journal's version-seal records ensures every committed version is recoverable from the append-only logs alone.
Conversely, to allow sealed \texttt{ShardGroupWal} segments to be reclaimed without losing historical admission metadata (\S\ref{sec:gc}), \ourmethod enforces a strict handoff invariant: a sealed \texttt{ShardGroupWal} segment is eligible for unlinking \emph{only after} \texttt{AsyncPublisher} has durably persisted every contained admission seal to \texttt{versions/<name>.json} and completed \texttt{fsync(versions\_dir)}.
Accordingly, on restart, \texttt{recover\_state\_dir()} executes a two-phase idempotent recovery:
(1)~it first loads all durably persisted \texttt{versions/*.json} descriptors into the version cache; and
(2)~it then scans the shard's remaining \texttt{ShardGroupWal} segments (filtering seals by \texttt{sandbox\_id}) and the sandbox's per-epoch segments (\texttt{epoch-*.data}) in monotonic generation order, verifies both header and payload IEEE CRC32 checksums on every record, halts cleanly at the first zeroed or torn tail left by a crash, replays all intact version seals on top (idempotently deduplicating by version ID and monotonic generation) to reconstruct the version cache and active overlay, and re-materializes any missing \texttt{versions/<name>.json} descriptors.

\paragraph{Hiding segment allocation off the rollback path.}
Rolling back to an ancestor $v_1$ whose journal segment already contains subsequent writes from an abandoned branch $v_2$ requires switching to a fresh segment so $v_1$'s sealed prefix \texttt{[0..off\_1)} remains strictly immutable across arbitrary tree searches.
Opening that segment lazily would push synchronous 4\,MiB pre-zeroing and host extent allocation into the next commit's \texttt{fdatasync}, creating latency spikes.
A per-sandbox background \texttt{SpareSegmentPool} avoids this by maintaining two pre-zeroed, flushed spare files in the sandbox state directory (ignored during recovery).
During \texttt{rollback()} or 1\,GiB rotation, \ourmethod pops a ready spare, atomically \texttt{rename()}s it to the next monotonic epoch segment (pairing this infrequent rotation with \texttt{fsync(state\_dir)} to extend crash durability from daemon \texttt{SIGKILL} to full host power loss without touching the steady-state 1-\texttt{fdatasync} commit path), and wakes the background thread to replenish a replacement spare while the agent executes its next step, keeping the subsequent commit a pure in-place overwrite.

\subsection{Live Rollback}\label{sec:design-hotswitch}

Observation~3 shows that layer-based histories make filesystem lookup latency grow with version depth and force expensive mount or tree reconstruction on rollback.
Selecting a saved logical view beneath a live MicroVM must additionally preserve surviving read-only descriptors and \texttt{mmap} mappings while preventing the unmodified guest VFS from serving stale page or dentry caches from an abandoned branch.
Rather than modifying the guest kernel as in out-of-tree filesystems like \texttt{DeltaFS}~\cite{dong2026deltabox}---which ties deployment to a specific kernel version and architecture---\ourmethod implements live rollback purely in host userspace over standard upstream \texttt{virtiofs}, running unchanged across stock Linux kernels, CPU architectures (\texttt{x86\_64} and \texttt{aarch64}), and VMMs. Concretely, in its default \texttt{cache=never} mode, \ourmethod disables guest caching on all state (\texttt{FOPEN\_DIRECT\_IO} and zero entry/attribute timeouts).
Exploiting the base-versus-overlay separation, \ourmethod also supports a split \texttt{--cache immutable} mode: read-only opens of unmodified base inodes enable guest page caching (\texttt{FOPEN\_KEEP\_CACHE} with bounded positive entry/attribute timeouts $T_{\text{imm}}$), whereas any writable open or first copy-on-write (CoW) promotion immediately transitions that inode to overlay state (\texttt{FOPEN\_DIRECT\_IO} and zero timeouts for all subsequent lookups/opens) and explicitly invalidates previously cached guest state.
Because returning \texttt{FOPEN\_DIRECT\_IO} on a new open alone does not evict already-cached guest dentries, attributes, or page-cache pages, \ourmethod enforces cache coherence on both first CoW promotion (or base-path unlink/rename) and \texttt{rollback()} by issuing host-initiated \texttt{FUSE\_NOTIFY\_INVAL\_INODE} and \texttt{FUSE\_NOTIFY\_INVAL\_ENTRY} notifications for affected paths when the \texttt{virtiofs} notification queue is negotiated; on stock \texttt{virtiofs} guests without a host-to-guest notification queue, \texttt{rollback()} returns the mutated-path diff set to the \texttt{virtio-serial} guest supervisor to flush guest caches for those paths before resuming, and \texttt{--cache immutable} is scoped to read-only base trees (falling back to strict \texttt{cache=never} if concurrent cached readers and writers on mutated base files require immediate cross-handle coherence without notification-queue support; \S\ref{sec:eval-e2e}).
\begin{algorithm}[t]
\caption{Live Hot-Switch Rollback \& Split-Generation Access}
\label{alg:rollback}
\footnotesize
\begin{algorithmic}[1]
\Function{LookupOrOpen}{$\mathit{ino}, \mathit{writable}$}
  \State $\mathit{gen} \gets 1\text{ if }\mathit{ino} \le N_{\text{base}}\text{ else }\mathit{overlay\_gen}[\mathit{ino}]$ \Comment{Base \texttt{gen} invariant}
  \If{$\mathit{ino} \in \mathit{overlay}$ \textbf{or} $\mathit{writable}$}
    \If{$\mathit{ino} \le N_{\text{base}}$ \textbf{and} $\mathit{ino} \notin \mathit{overlay}$}
      \State \textsc{PromoteCoW}($\mathit{ino}$); \textsc{InvalGuestInode}($\mathit{ino}$) \Comment{Evict cached base pages}
    \EndIf
    \State \Return $(\mathit{gen},\; \texttt{DIRECT\_IO},\; \mathit{timeout}=0)$
  \Else \Comment{Unmodified read-only base inode}
    \State \Return $(\mathit{gen}=1,\; \texttt{KEEP\_CACHE},\; \mathit{timeout}=T_{\text{imm}})$
  \EndIf
\EndFunction
\Statex
\Function{Rollback}{$\mathit{target}$}
  \State $\mathit{diff} \gets \textsc{DiffPaths}(\mathit{overlay}, \mathit{target})$
  \State $\mathit{chain} \gets \textsc{Ancestors}(\mathit{version\_cache}, \mathit{target})$ \Comment{Zero disk I/O}
  \State $\mathit{overlay}.\text{clear}()$; \textbf{replay} $\mathit{chain}$ into flat $\mathit{overlay}$ \Comment{$O(1)$ lookups}
  \State $\mathit{fs\_epoch} \gets \mathit{fs\_epoch} + 1$ \Comment{Advance epoch for new overlay inodes}
  \ForAll{$p \in \mathit{diff}$}
    \State \textsc{InvalGuestEntryAndInode}($p$) \Comment{Drop stale guest cache}
  \EndFor
  \ForAll{$h \in \mathit{open\_handles}$}
    \If{$h.\mathit{ro}$ \textbf{and} $\textsc{UnmodifiedIntact}(h.\mathit{ino}, \mathit{target})$}
      \State \textbf{preserve} $h$ \Comment{Avoids guest \texttt{SIGBUS}}
    \Else
      \State \textbf{invalidate} $h$ (\texttt{EBADF}/\texttt{ESTALE}) \Comment{Drop abandoned handles}
    \EndIf
  \EndFor
  \State $\mathit{active\_seg} \gets \mathit{SpareSegmentPool}.\textsc{PopAndRename}()$
\EndFunction
\end{algorithmic}
\end{algorithm}

Live hot-switching rests on three invariants (Algorithm~\ref{alg:rollback}):

\begin{enumerate}[leftmargin=*,itemsep=2pt,topsep=2pt]
  \item \textbf{Flat view reconstruction for depth-free lookups.}
  On \texttt{rollback(sb, target)}, \ourmethod resolves \texttt{target}'s ancestry chain from the in-memory version cache (zero disk I/O), clears the sparse overlay maps, replays the target deltas once in memory into a single flat overlay atop the immutable base, and claims a fresh monotonic segment from \texttt{SpareSegmentPool}.
  Because all active state collapses into one flat overlay, all subsequent guest lookups remain strictly $O(1)$ in checkpoint history depth $D$.

  \item \textbf{Split FUSE generation semantics and base-generation invariance.}
  Rolling back must force the guest VFS to drop stale mutable dentries without triggering Linux \texttt{fs/fuse/dir.c}'s \texttt{fuse\_make\_bad()}, which permanently poisons an inode with \texttt{EIO} if a lookup returns a different \texttt{generation} for a \texttt{nodeid} still present in the guest inode cache (for example, while another process holds an open read-only descriptor or \texttt{mmap}).
  \ourmethod partitions the inode ID space into static base inodes ($i \le N_{\text{base}}$ from \texttt{AGFSBIN1}) and disjoint newly created overlay inodes ($i > N_{\text{base}}$), maintaining a monotonic atomic epoch counter \texttt{fs\_epoch} (initialized to 1 and incremented on every rollback) and emitting on lookup/creation:
  {\small\[
    \texttt{Entry.gen}(i) = \begin{cases}
      1 & \text{if } i \le N_{\text{base}} \text{ (base-origin, unmodified or CoW-promoted),} \\
      \texttt{overlay\_gen}[i] & \text{if } i > N_{\text{base}} \text{ (newly created at } \texttt{fs\_epoch}\text{).}
    \end{cases}
  \]}
  Crucially, base-origin inodes ($i \le N_{\text{base}}$) retain \texttt{Entry.gen}$(i) = 1$ \emph{invariantly} across unmodified reads, live CoW promotions, and rollbacks.
  Thus, even after a prior rollback ($\texttt{fs\_epoch} \ge 2$), if Process~A holds a live \texttt{O\_RDONLY} descriptor on unmodified base file \texttt{foo} ($i \le N_{\text{base}}$, \texttt{i\_generation = 1}) while Process~B opens \texttt{foo} writable and promotes it into the overlay, subsequent lookups of \texttt{foo} still return \texttt{gen = 1}, making \texttt{fuse\_make\_bad()} structurally impossible on any base-origin inode.
  Stale guest caches for CoW-promoted or rolled-back base paths are instead evicted cleanly via \texttt{FOPEN\_DIRECT\_IO} / zero timeouts and explicit inode/entry invalidation (without altering \texttt{i\_generation}).
  Meanwhile, newly created overlay inodes ($i > N_{\text{base}}$) receive $\texttt{overlay\_gen}[i] = \texttt{fs\_epoch}$ at creation; incrementing \texttt{fs\_epoch} on rollback guarantees that any stale overlay dentry from an abandoned branch fails generation validation while Invariant~3 invalidates all open handles to abandoned-branch inodes.

  \item \textbf{Selective read-only handle preservation.}
  Invalidating all open file handles during rollback would crash surviving guest processes with \texttt{SIGBUS} whenever demand-paged executables (\texttt{/usr/bin/python3}) or shared libraries (\texttt{libc.so}) fault.
  \ourmethod therefore filters the daemon's open-handle table on rollback: every read-only handle (\texttt{O\_RDONLY}) whose target inode remains intact in the restored view (and was not mutated on the abandoned branch) is preserved, while writable, truncated, or modified/deleted-inode handles from the abandoned branch are cleanly invalidated (\texttt{EBADF}/\texttt{ESTALE}).
\end{enumerate}

\subsection{Coupled Process State}\label{sec:design-coupled}

Coding agents routinely carry live interpreter/REPL sessions, AST caches, or search trees in memory across turns; rolling back files without matching process memory causes state divergence.
Rather than bolting an external CRIU dump directory onto a separate overlay filesystem~\cite{dong2026deltabox}---which splits durability across two metadata domains---\ourmethod binds process state directly into its filesystem version DAG through two complementary paths tailored to execution locality:

\paragraph{In-VM hot path via CoW process trees.}
Mainstream coding and tool-use agents typically pause at single-threaded or quiescent supervisor/interpreter boundaries between turns (consistent with DeltaBox's frozen-template \texttt{fork()} model~\cite{dong2026deltabox}).
When exploring branches inside a live MicroVM at such boundaries, serializing memory to disk is unnecessary because the guest kernel already provides copy-on-write page-table sharing.
At checkpoint $v_k$, the host seals \ourmethod version $v_k$ via 1-\texttt{fdatasync} with \texttt{proc\_state\_ref = "cow-fork:v\_k"}, while the guest supervisor executes \texttt{os.fork()}.
The parent remains frozen at $v_k$ in guest RAM while the child executes the next risky edit/test step.
On rollback to $v_k$, the supervisor terminates the failed child, invokes host \texttt{rollback(sb, v\_k)} over \texttt{virtio-serial}, and forks a fresh child from the frozen parent---achieving consistent memory+FS rollback with zero CRIU overhead and zero guest kernel modules.
Because Invariant~3 (\S\ref{sec:design-hotswitch}) invalidates all writable file handles across rollback, the frozen parent process in this hot path must not rely on open writable file descriptors surviving across rollback (holding only read-only handles such as binaries/libraries and opening or reopening writable files after \texttt{fork()}).
Workloads with active multi-threaded background runtimes, persistent writable descriptors, or cross-VM migration needs naturally fall back to the cold path below.

\paragraph{Cross-VM cold path via unified state objects.}
For durable persistence across VM shutdown, idle pause, multi-threaded checkpoints, or horizontal $1{\rightarrow}N$ fan-out, process state must survive outside guest RAM without re-dumping immutable binaries.
Because executables and shared libraries already reside zero-copy inside \texttt{AGFSBIN1}, the guest supervisor triggers application-level serialization (or an optional incremental CRIU anonymous-page dump) directly into a reserved virtual namespace path \texttt{/.agentfs/proc/<ver>.state} (isolated from standard POSIX rootfs directories to prevent path collisions).
The host daemon treats \texttt{/.agentfs/proc/<ver>.state} strictly as opaque, untrusted guest data---never parsing or deserializing its contents in the host TCB---and merely records its reference in \texttt{proc\_state\_ref}.
The host then invokes \texttt{commit()}, sealing both the filesystem delta and \texttt{proc\_state\_ref} atomically under the journal's single \texttt{fdatasync()} (for inline state payloads; if an oversized state blob spills to an out-of-band private extent, that extent is \texttt{fdatasync()}'d prior to sealing the journal record, \S\ref{sec:design-journal}).
A sibling MicroVM subsequently created via \texttt{spawn(ver)} ($O(1)$ branch setup) mounts both the exact filesystem snapshot and its paired process-state object from one atomic version DAG and resumes from \texttt{<ver>.state}.

\subsection{Reclamation and Isolation}\label{sec:gc}\label{sec:security}

\paragraph{Stall-free segment reclamation.}
Exploratory MCTS and RL trees routinely generate tens to hundreds of ephemeral checkpoints, most belonging to pruned branches; reclaiming them via log compaction would stall active sandboxes and amplify writes.
Because \ourmethod isolates each rolled-back branch onto its own monotonically numbered journal segment (\texttt{epoch-XXXXXX.data}), dead branches can be reclaimed by whole-segment deletion with zero copying.
\ourmethod exposes an online \texttt{gc(keep\_roots)} control RPC that executes in four steps:
(1)~flush \texttt{AsyncPublisher} so version metadata is quiescent;
(2)~compute the transitive ancestry closure of the caller-specified \texttt{keep\_roots} unioned with the mounted sandbox's current parent version;
(3)~delete unreachable \texttt{versions/*.json} descriptors and evict them from the version cache; and
(4)~under the version-state lock, snapshot \emph{both} the protected segment set (the active segment, every journal segment and private extent referenced by any retained version, and any source file backing live in-memory overlay inodes) \emph{and} the finite candidate set of sealed \texttt{epoch-$k$.data} segments bounded by the current monotonic \texttt{max\_epoch} ($k \le \texttt{max\_epoch}$ and not in the protected set), and then unlink only those pre-captured candidate segments outside the lock in $O(1)$ per segment.
Because any concurrent \texttt{rollback()} or 1\,GiB rotation that runs after the lock is released renames a spare segment to $\texttt{epoch-}(\texttt{max\_epoch}+1)\texttt{.data}$, its epoch strictly exceeds \texttt{max\_epoch} and it is never touched by the in-flight GC pass---eliminating TOCTOU races without blocking active I/O.
As the trade-off of compaction-free whole-segment reclamation, dead sequential versions appended to the same segment as a retained ancestor (prior to a rollback or 1\,GiB rotation) remain on disk until every version referencing that segment becomes unreachable, trading minor intra-segment space retention for zero-copy, stall-free reclamation.
Similarly, each shard's shared \texttt{ShardGroupWal} rotates to a fresh pre-zeroed segment upon reaching its size cap, and a sealed WAL segment is eligible for unlinking \emph{only after} \texttt{AsyncPublisher} has durably persisted every admission seal it contains to \texttt{versions/*.json} with \texttt{fsync(versions\_dir)} (or after the corresponding versions have been reclaimed), bounding shared-WAL footprint while preserving the two-phase recovery invariant (\S\ref{sec:design-journal}).

\paragraph{Descriptor-only structural isolation.}
We assume an untrusted AI agent executing arbitrary code inside a KVM MicroVM guest, while the host kernel, VMM (QEMU or Cloud Hypervisor), and host userspace \ourmethod daemon form the trusted computing base (TCB).
Unlike \texttt{virtiofsd} + OverlayFS deployments that translate guest requests into host VFS pathname syscalls (\texttt{openat2}, \texttt{linkat}, \texttt{renameat2})---exposing host path-traversal and symlink-race surfaces---\ourmethod resolves all namespace lookups purely in memory against \texttt{AGFSBIN1} and the per-sandbox overlay map, performing host I/O exclusively via pre-opened file descriptors and bounds-checked \texttt{pread}/\texttt{pwrite} offsets.
Host path traversal, symlink races, and cross-sandbox FD leakage are therefore structurally impossible.
Similarly, guest writes into the reserved virtual path \texttt{/.agentfs/proc/<ver>.state} (\S\ref{sec:design-coupled}) are treated strictly as opaque, untrusted user payloads confined to the sandbox's own journal/extent quota and are never parsed or deserialized by the host daemon.
Shared layer-store packs are opened \texttt{O\_RDONLY} with hole-punching disabled, confining all mutations to per-sandbox state directories; the daemon can be further confined with \texttt{seccomp-bpf} (restricting syscalls to a minimal descriptor-I/O and state-directory subset while excluding arbitrary host pathname traversal) and Landlock while keeping \emph{zero} guest kernel attack surface.
Consistent with DeltaBox~\cite{dong2026deltabox}, rollback restores sandbox filesystem and process memory state, whereas external network side effects require egress proxying or external compensation.

\section{Evaluation}\label{sec:eval}

\begin{figure*}[t]
  \centering
  \includegraphics[width=\textwidth]{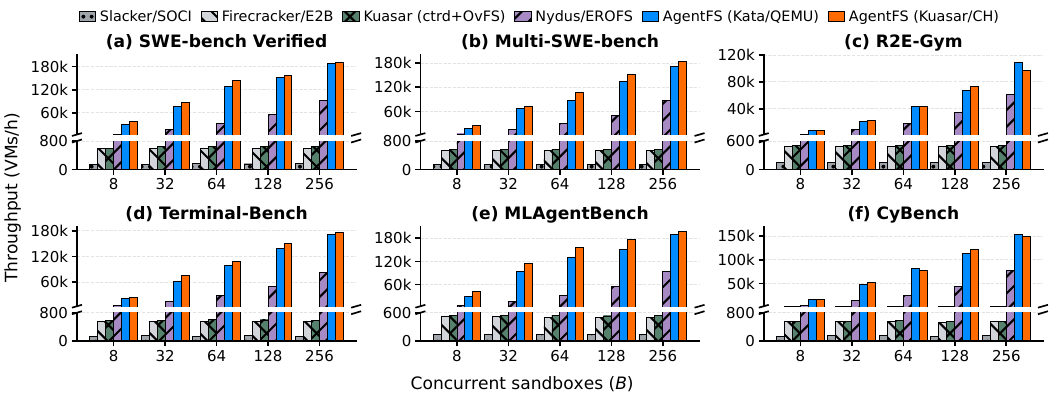}
  \caption{End-to-end 100k-sandbox live KVM MicroVM admission throughput across six cross-domain AI-agent benchmarks and six systems (Slacker/SOCI~\cite{harter2016slacker}, Firecracker/E2B~\cite{agache2020firecracker}, Kuasar~\cite{kuasar}, Nydus/EROFS~v2.3.5~\cite{gao2019erofs,nydus}, and \ourmethod on Kata/QEMU-KVM~8.2.0 and Kuasar/Cloud Hypervisor~v50.0.0) on Testbed~B ($B=8\text{--}256$, verified writable guest boot): coding/RL suites (a)~\texttt{SWE-bench Verified}, (b)~\texttt{Multi-SWE-bench}, and (c)~\texttt{R2E-Gym}; non-SWE agent domains (d)~\texttt{Terminal-Bench}, (e)~\texttt{MLAgentBench}, and (f)~\texttt{CyBench}.}
  \label{fig:e1-100k}
\end{figure*}

We evaluate \ourmethod across the stateful AI-agent sandbox lifecycle to answer five questions:
(1)~\emph{Admission}: How well do materialization-free ingestion and single-flight layer deduplication scale across live KVM boots, 100k clusters, and cold/warm boundaries (\S\ref{sec:eval-admission})?
(2)~\emph{Durable versioning}: Can single-barrier CoW journaling sustain millisecond checkpoints across concurrency, delta sizes, and coupled process state (\S\ref{sec:eval-ckpt})?
(3)~\emph{Branching and rollback}: Does flat view reconstruction deliver depth-free lookups and live in-VM rollback over unmodified guests (\S\ref{sec:eval-branch})?
(4)~\emph{End-to-end and steady state}: What are the end-to-end gains on cluster-scale coding-agent search and RL rollouts, and what is the runtime cost of userspace \texttt{virtiofs} caching (\S\ref{sec:eval-e2e})?
(5)~\emph{Reliability and overhead}: Does \ourmethod survive crashes without corruption, reclaim dead branches without stalling active load, and bound auxiliary costs (\S\ref{sec:eval-reliability})?

\subsection{Experimental Setup}\label{sec:eval-setup}

\paragraph{Prototype implementation.}
We implemented \ourmethod in 11,323 lines of Go and Rust (excluding vendored upstream \texttt{virtiofsd} protocol glue and evaluation scripts), compatible with unmodified Cloud Hypervisor~v50.0.0, QEMU/KVM~8.2.0, and stock Linux guests: a Go OCI admission builder (4,431 LoC), a Rust userspace \texttt{virtiofs} runtime daemon (6,892 LoC, raising per-process descriptor limits for dense pools with $G \ge 64$), and a $\sim$150 LoC Python guest supervisor over \texttt{virtio-serial}.

\paragraph{Two-tier hardware testbeds.}
We separate single-host MicroVM fidelity from cluster-scale RL rollout throughput across two tiers:
\begin{itemize}[leftmargin=*,itemsep=1pt,topsep=2pt]
  \item \textbf{Testbed~A (MicroVM Fidelity \& Coding-Agent Host):} Intel Core i9-14900K (32 logical CPUs), 125\,GiB DDR5 RAM, local NVMe SSD, Ubuntu 24.04 (Linux~7.0.0), running Cloud Hypervisor~v50.0.0 and QEMU/KVM on dedicated physical cores.
  \item \textbf{Testbed~B (Cluster-Scale RL Rollout Servers):} Dual-socket Kunpeng~950 7592C (384 logical CPUs @ 2.3\,GHz, 4 NUMA nodes, \texttt{aarch64}), 1.0\,TiB RAM, 21\,TiB LVM \texttt{ext4} array, openEuler~24.03 SP3 (Linux~6.6.0, KVM enabled), \texttt{containerd~v2.4.2}.
\end{itemize}

\paragraph{Workloads and baselines.}
We evaluate \ourmethod across six cross-domain AI-agent benchmarks calibrated to 510 public Docker Hub image manifests (\S\ref{sec:mot-empirical})---three coding/RL suites (\texttt{SWE-bench Verified}~\cite{swebench_verified}, \texttt{Multi-SWE-bench}~\cite{zan2025multiswebench}, \texttt{R2E-Gym}~\cite{jain2025r2e}) and three non-SWE domains (\texttt{Terminal-Bench} DevOps/CLI, \texttt{MLAgentBench} data science, and \texttt{CyBench} cybersecurity)---plus \texttt{SWE-rebench}~\cite{swerebench} repositories for MCTS code repair, GRPO RL rollouts, build/test suites, and crash/GC stress.
Specifically, to eliminate external registry network variance while preserving real-world compression and layer-sharing behavior, our 100k-scale admission suites construct multi-layer OCI images matching the layer counts, compressed/unpacked byte distributions, and cross-image layer-reuse profiles sampled from those 510 public manifests (Figure~\ref{fig:motivation}(b)).
We compare against academic and production baselines under matched durability boundaries: Slacker/AWS SOCI~v0.11~\cite{harter2016slacker,soci_snapshotter}, Firecracker/E2B~\cite{agache2020firecracker}, Kuasar (\texttt{containerd}+OverlayFS+\texttt{virtiofsd})~\cite{kuasar}, and Nydus/EROFS~v2.3.5 (writable OverlayFS with \texttt{fsync} parity)~\cite{gao2019erofs,nydus} for admission; OverlayFS-\texttt{tar}, Stacked OverlayFS, loopback Btrfs and XFS reflink, CRIU~4.2, and official DeltaBox (Linux~6.8 \texttt{DeltaFS} + CRIU~4.2 + template pool~\cite{dong2026deltabox}, which requires \texttt{x86\_64} KVM on Testbed~A) for versioning, branching, and coupled C/R; and stock \texttt{virtiofsd}+OverlayFS for guest execution.
All measurements report medians without outlier removal.

% ==============================================================================
% ADMISSION
% ==============================================================================
\subsection{Sandbox Admission}\label{sec:eval-admission}

\begin{figure}[t]
  \centering
  \includegraphics[width=\columnwidth]{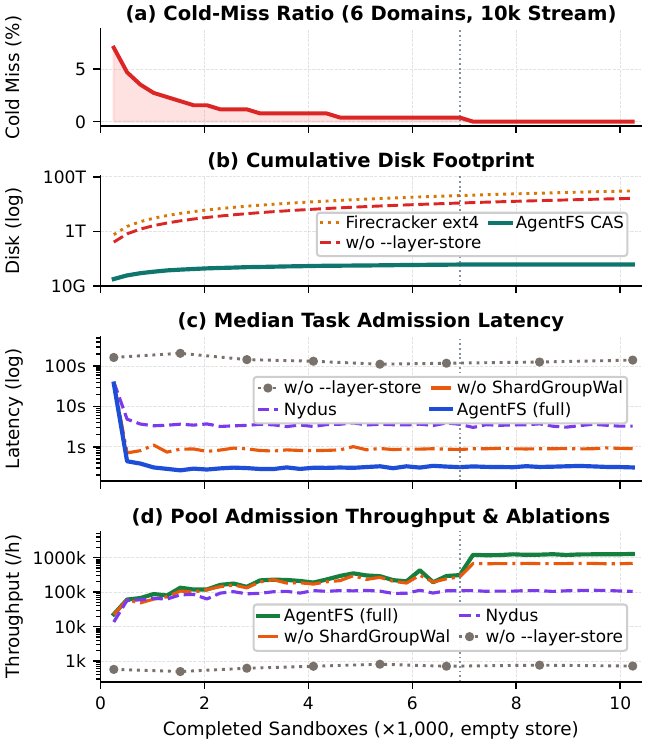}
  \caption{Four-track storage/runtime-pool admission dynamics (excluding VMM boot) from an empty store across the opening 10,240 sandboxes of a 100,096-sandbox six-domain stream (96 unique bases, $B=256$, Testbed~B): (a)~cold-miss ratio, (b)~cumulative disk footprint, (c)~median task latency, and (d)~storage/runtime-pool admission throughput with group-commit WAL and shared-layer-store ablations.}
  \label{fig:e1-action}
\end{figure}

We separate \emph{end-to-end live KVM MicroVM boot admission} (image admission, writable provisioning, VMM launch, and verified writable guest execution; Figure~\ref{fig:e1-100k} and Table~\ref{tab:e1-mixed-heat}) from \emph{storage/runtime-pool admission without VMM boot} (isolating the host storage and admission layer; Figure~\ref{fig:e1-action}).

\paragraph{End-to-end 100k live KVM admission across six cross-domain benchmarks.}
Across all six coding and non-SWE AI-agent benchmarks evaluated for 100,000-sandbox live KVM admission on Testbed~B (100\% writable guest boot verification across multi-batch live runs at each concurrency $B=8\text{--}256$, with 100k completion times derived from each system's measured steady-state live boot throughput), \ourmethod outperforms every baseline at every concurrency $B=8\text{--}256$ (Figure~\ref{fig:e1-100k}).
At $B=256$, \ourmethod sustains 96.3k--196.3k\,VMs/h across Cloud Hypervisor and QEMU/KVM (0.51--1.04\,h per 100k live boots), beating durable Nydus/EROFS by 1.59--8.30$\times$ ($>2.0\times$ across five of six suites even at peak concurrency) and conventional container/MicroVM stacks by 191--1,380$\times$.
On Testbed~A NVMe ($B=1\text{--}8$), \ourmethod similarly beats stock and \texttt{igzip}-accelerated Kuasar by 1.53--3.31$\times$ cold and 12.6--23.8$\times$ warm with 50.9\% less disk, and executes 10,240/10,240 consecutive live KVM boots to completion in 7.54\,min with zero failures.

Conventional stacks serialize before the VMM starts---Slacker/SOCI stalls on metadata-store locks, Firecracker/E2B thrashes on per-VM \texttt{ext4} formatting, and Kuasar serializes on tar extraction---whereas \ourmethod's single-flight CAS layer store, sharded base-image pool, immutable-base guest caching, and \texttt{ShardGroupWal} group commit (\S\ref{sec:design-admission}--\S\ref{sec:design-journal}, collapsing $B=256$ admission latency from 1.39\,s to 12\,ms) eliminate both tree materialization and $B$-way \texttt{fdatasync} storms.
Even as cross-task layer reuse drops from 82.0\% (\texttt{MLAgentBench}) to 4.6\% (squashed \texttt{R2E-Gym}), \ourmethod still sustains $\sim$100k\,VMs/h while avoiding Nydus+OverlayFS's slow \texttt{tar} checkpoints, depth-coupled lookups, and lack of live rollback (\S\ref{sec:eval-ckpt}--\S\ref{sec:eval-branch}).

\paragraph{Cluster-scale storage/runtime-pool conversion (100,000 sandboxes, no VMM boot).}
To stress host storage saturation independently of VMM boot time, we run full 100,000-sandbox storage/runtime-pool admission streams to completion on Testbed~B.
Even using standalone per-sandbox ingestion without runtime-pool sharing, \ourmethod converts 100,000 distinct writable sandboxes to completion in 49.35\,min (121.6k/h average, zero failures) while capping shared CAS disk at 190.9\,GiB (99.85\% deduplication against 128\,TiB logical volume)---versus 135--629\,h projected from verified linear prefixes for \texttt{containerd}+OverlayFS, Firecracker/E2B, and AWS SOCI on identical hardware (rather than running multi-day baseline jobs to exhaustion).
With the sharded runtime pool and \texttt{ShardGroupWal} over a six-domain empty-store stream (Figure~\ref{fig:e1-action} traces the opening 10,240 sandboxes), \ourmethod absorbs all cold bases by task 6.9k and finishes all 100,096 sandboxes in 7.61\,min (789.7k/h average, 1.2M--1.35M/h warm steady-state at 0.33\,s median latency) while holding CAS disk flat at 61.6\,GiB.
Disabling the shared layer store slows 10k admission by 80.3$\times$ and expands disk linearly; disabling \texttt{ShardGroupWal} caps warm throughput via per-sandbox \texttt{fdatasync} contention (Figure~\ref{fig:e1-action}(c--d)).
Un-\texttt{fsync}'d read-only Nydus finishes the full 100k storage conversion in 22.94\,min by omitting crash durability and writable provisioning; \ourmethod stays within $2.15\times$ of that read-only bound while emitting crash-safe writable sandboxes.

\paragraph{Mixed-heat isolation and full cold-to-warm spectrum.}
Across the full 0\%--100\% cold-miss spectrum at $B=128$ (Table~\ref{tab:e1-mixed-heat}), \ourmethod outperforms durable Nydus by 1.76--3.25$\times$ and \texttt{containerd}+OverlayFS by 20.9--322$\times$, while keeping warm live-KVM median latency flat at 1.52--2.28\,s even when half of concurrent admissions are cold misses.
Traditional stacks serialize all admissions behind global metadata locks or per-sandbox image merging, whereas \ourmethod's lock-free warm fast path and single-flight CAS ingestion isolate warm sandboxes from cold misses.
At 100\% cold starts, both \ourmethod and durable Nydus approach Testbed~B's LVM writeback ceiling; pushing concurrency further to $B=384$ peaks at 242.9k/h at the cost of NUMA tail amplification (\texttt{p99}=13.8\,s vs.\ 4.6\,s at $B=64$).

\begin{table}[t]
  \centering
  \footnotesize
  \setlength{\tabcolsep}{3.5pt}
  \caption{Mixed cold+warm live KVM admission across the full 0\%--100\% cold spectrum on Testbed~B ($B=128$, 6-domain avg, \texttt{fsync}+writable parity).}
  \label{tab:e1-mixed-heat}
  \begin{tabular}{@{}lrrrr@{}}
    \toprule
    \textbf{Cold Mix} & \textbf{\ourmethod (/h)} & \textbf{Warm \texttt{p50}} & \textbf{Nydus (/h)} & \textbf{\texttt{ctrd}+OvFS (/h)} \\
    \midrule
    0\% (warm)  & \cellcolor{green!18}182,812 & \cellcolor{green!14}2.19\,s & \cellcolor{yellow!14}56,185 & \cellcolor{red!16}568 \\
    5\% cold    & \cellcolor{green!14}106,907 & \cellcolor{green!14}2.28\,s & \cellcolor{yellow!10}41,023 & \cellcolor{red!16}568 \\
    10\% cold   & \cellcolor{green!10}75,976  & \cellcolor{green!14}2.15\,s & \cellcolor{orange!10}32,306 & \cellcolor{red!16}568 \\
    25\% cold   & \cellcolor{yellow!14}40,673 & \cellcolor{green!16}1.89\,s & \cellcolor{orange!14}19,728 & \cellcolor{red!16}567 \\
    50\% cold   & \cellcolor{orange!12}22,921 & \cellcolor{green!18}1.52\,s & \cellcolor{red!10}11,965    & \cellcolor{red!16}566 \\
    100\% (cold)& \cellcolor{orange!16}11,786 & ---                                  & \cellcolor{red!14}6,695     & \cellcolor{red!16}564 \\
    \bottomrule
  \end{tabular}
\end{table}

% ==============================================================================
% CHECKPOINTING
% ==============================================================================
\subsection{Durable Checkpointing}\label{sec:eval-ckpt}\label{sec:eval-e2}\label{sec:eval-e4}

\begin{figure}[t]
  \centering
  \includegraphics[width=\columnwidth]{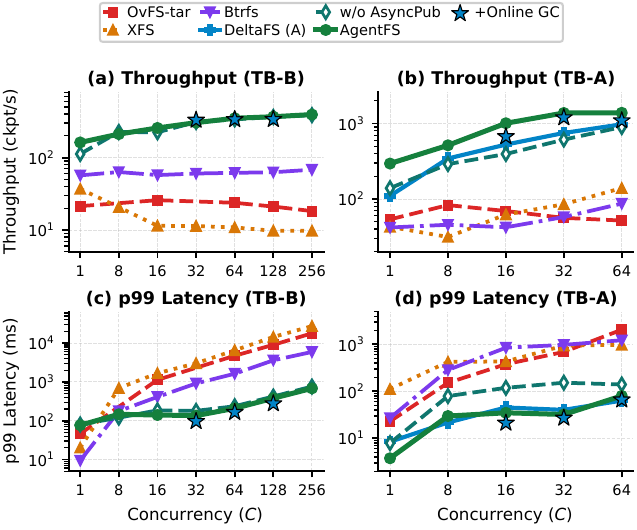}
  \caption{Concurrent durable checkpointing (1\,MiB/turn) across identical baselines, \texttt{AsyncPublisher} ablation, and Online GC interference (stars) on both hardware tiers: (a,~c)~Testbed~B cluster array ($C=1\text{--}256$) and (b,~d)~Testbed~A local NVMe ($C=1\text{--}64$, additionally including x86-only DeltaBox \texttt{DeltaFS} on \texttt{ext4+fsync}).}
  \label{fig:e2-conc}
\end{figure}

\paragraph{Concurrent durable checkpointing and DeltaBox comparison.}
\ourmethod scales durable checkpointing monotonically to 393.3\,ckpt/s on Testbed~B ($C=256$, 10,240 checkpoints in 26.0\,s, \texttt{p99}=0.68\,s) and 1,387.6\,ckpt/s on Testbed~A NVMe ($C=64$), outperforming every durable filesystem baseline including kernel-patched DeltaBox \texttt{DeltaFS} (Figure~\ref{fig:e2-conc}).
At $C=256$ on Testbed~B, \ourmethod outperforms durable Btrfs by 5.8$\times$, 20-turn OverlayFS-\texttt{tar} by 37.8$\times$, and XFS reflink by 40.5$\times$ while keeping \texttt{p99} sub-second; on identical Testbed~A NVMe cores ($C=1\text{--}64$), it beats durable \texttt{DeltaFS} by 1.42--2.68$\times$ in throughput and up to 2.25$\times$ in \texttt{p99}.
Whereas OverlayFS-\texttt{tar} re-archives cumulative edits and Btrfs/XFS serialize metadata trees under global syncs, \ourmethod streams only dirty blocks into pre-zeroed segments under one \texttt{fdatasync} and offloads descriptor publication to batch-coalesced \texttt{AsyncPublisher} (\S\ref{sec:design-journal}), which improves NVMe throughput by 1.54--2.56$\times$ and cuts \texttt{p99} up to 4.75$\times$ over synchronous 3-\texttt{fsync} commits.
Volatile \texttt{tmpfs} \texttt{DeltaFS} reaches 3.0k--5.3k\,ckpt/s only by sacrificing crash durability.

\begin{figure}[t]
  \centering
  \includegraphics[width=\columnwidth]{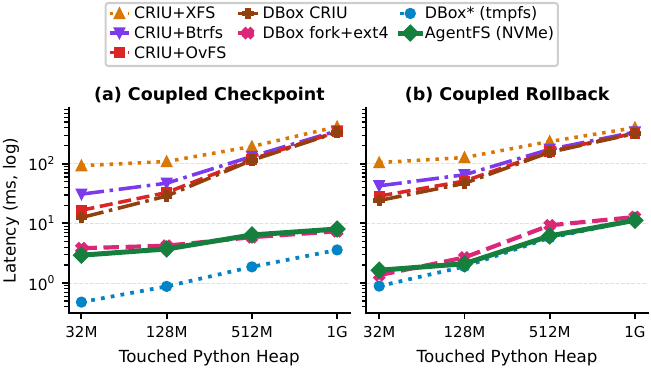}
  \caption{Coupled process and filesystem C/R latency across 32\,MiB--1\,GiB touched Python heaps (16\,MiB FS delta, Testbed~A NVMe): (a)~checkpoint and (b)~rollback (*DeltaBox Fast uses volatile \texttt{tmpfs} without disk sync).}
  \label{fig:e4-coupled}
\end{figure}

\paragraph{Coupled process and filesystem C/R (32\,MiB--1\,GiB heaps).}
\ourmethod delivers 4.3--41.8$\times$ faster durable coupled checkpoints (2.93--8.05\,ms vs.\ 12.5--416\,ms across 32\,MiB--1\,GiB heaps) and 14.8--26.0$\times$ faster durable coupled rollback (1.64--6.16\,ms vs.\ 24.2--160.4\,ms across 32--512\,MiB heaps) than CRIU-based DeltaBox and CoW-FS+CRIU stacks, while matching volatile \texttt{tmpfs} DeltaBox on hot rollback (1.64--11.27\,ms up to 1\,GiB, with filesystem hot-switch flat at 0.37--0.65\,ms) with zero guest-kernel patches (Figure~\ref{fig:e4-coupled}).
Rather than serializing full process memory pages via CRIU on every step, \ourmethod couples quiescent in-VM \texttt{os.fork()} page-table sharing to one durable filesystem commit (\S\ref{sec:design-coupled}), while cold cross-VM state objects commit in 2.87\,ms and spawn siblings in 0.84\,ms.
Hot rollback latency scales strictly with guest page-table teardown ($\sim$10\,ms/GiB), matching volatile DeltaBox's fast path without giving up NVMe durability.

\begin{figure}[t]
  \centering
  \includegraphics[width=\columnwidth]{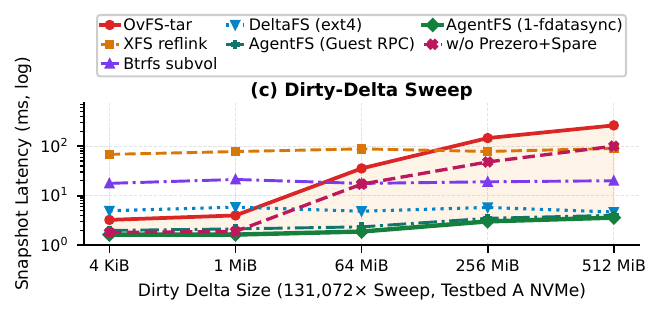}
  \caption{Durable snapshot latency across a $131{,}072\times$ dirty-delta sweep (4\,KiB--512\,MiB, Testbed~A NVMe) comparing five systems and the \texttt{SpareSegmentPool} ablation.}
  \label{fig:eval-e2}
\end{figure}

\paragraph{Delta-size invariance (4\,KiB--512\,MiB) and rotation ablations.}
Across a 131,072$\times$ dirty-delta sweep inside a live KVM MicroVM (Figure~\ref{fig:eval-e2}), \ourmethod keeps durable snapshot latency nearly flat at 1.64--3.61\,ms (1.99--4.02\,ms end-to-end guest RPC), beating OverlayFS-\texttt{tar} by up to 73.0$\times$, XFS reflink by 24.9--47.5$\times$, Btrfs by 5.6--13.0$\times$, and durable \texttt{DeltaFS} by 1.3--3.6$\times$.
Because dirty 4\,KiB chunks stream into pre-zeroed segments during writes, committing seals only a compact delta record under one \texttt{fdatasync} (\S\ref{sec:design-journal}); the slight rise at 512\,MiB reflects NVMe writeback flushing rather than data copying.
For branch rotation, \texttt{SpareSegmentPool} (100\% hit rate under realistic multi-second LLM think intervals) removes segment pre-zeroing from the critical path, cutting post-rollback and cold-state commits by 2.47--2.87$\times$ (from 7.2--8.2\,ms down to $\sim$2.9\,ms; dashed line in Figure~\ref{fig:eval-e2}).

% ==============================================================================
% BRANCHING AND LIVE ROLLBACK
% ==============================================================================
\subsection{Branching and Live Rollback}\label{sec:eval-branch}\label{sec:eval-e3}

\begin{figure}[t]
  \centering
  \includegraphics[width=\columnwidth]{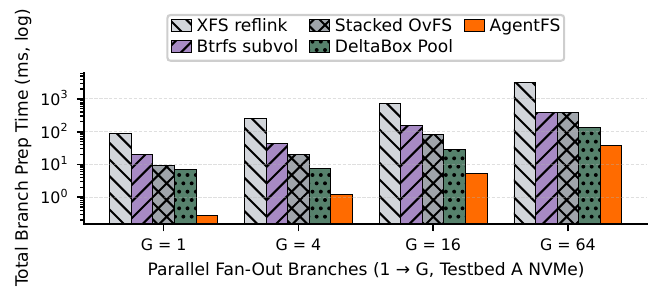}
  \caption{Parallel $1{\rightarrow}G$ fan-out preparation latency ($G=1\text{--}64$, 5-round medians, Testbed~A NVMe) across five systems.}
  \label{fig:eval-e3-fanout}
\end{figure}

\paragraph{Parallel $1{\rightarrow}N$ fan-out and shared daemon RSS.}
\ourmethod prepares parallel $1{\rightarrow}G$ branches 3.5--86$\times$ faster than all four baselines while cutting per-VM host memory by $>30\times$ through reference-counted base sharing (Figure~\ref{fig:eval-e3-fanout}).
On a 69,552-file (3.04\,GiB) rootfs, \ourmethod scales monotonically from 0.28\,ms ($G=1$) to 37.2\,ms ($G=64$, 0.58\,ms/branch), beating Stacked OverlayFS (10.2$\times$), Btrfs (10.3$\times$), XFS reflink (86.0$\times$), and DeltaBox's template pool (3.5$\times$).
Whereas OverlayFS pays linear kernel \texttt{mount(2)} overhead and Btrfs/XFS duplicate metadata trees, \ourmethod shares a single 55.5\,MiB in-memory base image across branches (\S\ref{sec:design-journal}), bounding marginal daemon RSS to 0.98--1.38\,MiB/VM at 65 VMs (and 0.47\,MiB/VM across 2,112 VMs on Testbed~B).

\begin{figure}[t]
  \centering
  \includegraphics[width=\columnwidth]{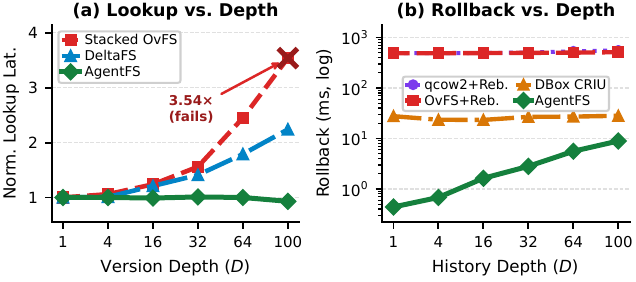}
  \caption{Version-history depth scaling ($D=1\text{--}100$, Testbed~A): (a)~normalized 600-file \texttt{stat} latency across Stacked OverlayFS, DeltaBox \texttt{DeltaFS}, and \ourmethod; (b)~rollback latency vs.\ depth comparing OverlayFS-\texttt{tar}+reboot, DeltaBox CRIU (32\,MiB min), and \ourmethod live hot-switch.}
  \label{fig:e3-depth}
\end{figure}

\paragraph{Live hot-switch rollback, rollback storms, and depth-free execution.}
In-place hot-switching rolls back a running KVM MicroVM in 1.28--1.49\,ms end-to-end (0.11--0.25\,ms host internal, $>300\times$ faster than \texttt{tar}+reboot's $\sim$476\,ms) while passing 100\% of DeltaBox's \S6.3.3 semantic suite~\cite{dong2026deltabox}.
Across a 10,240-op concurrent rollback storm on Testbed~B ($C=1\text{--}256$), median rollback stays flat at 0.08--0.10\,ms; across stacked version depth $D=1\text{--}100$ (Figure~\ref{fig:e3-depth}), 600-file lookup remains $O(1)$ flat inside live KVM (host replay $<9$\,ms at $D=100$), whereas Stacked OverlayFS degrades 3.54$\times$ and fails at $D\approx 100$ on Linux's 4\,KiB \texttt{mount(2)} option limit, and kernel-patched \texttt{DeltaFS} degrades 2.24$\times$.
By reconstructing one flat overlay in RAM and splitting immutable vs.\ mutable FUSE generations, \ourmethod decouples lookup cost from history depth without breaking surviving read-only descriptors or \texttt{mmap}s (\S\ref{sec:design-hotswitch}).
Under synthetic zero-think-time rollback+recommit storms, sustained cycle rate caps at $\sim$100/s on Testbed~B's RAID writeback ceiling, which outpaces single-threaded spare-pool refill unless separated by normal LLM think intervals.

% ==============================================================================
% END-TO-END AGENTS AND STEADY-STATE
% ==============================================================================
\subsection{End-to-End Agents and Steady-State}\label{sec:eval-e2e}\label{sec:eval-e5}\label{sec:eval-e6}

\begin{figure}[t]
  \centering
  \includegraphics[width=\columnwidth]{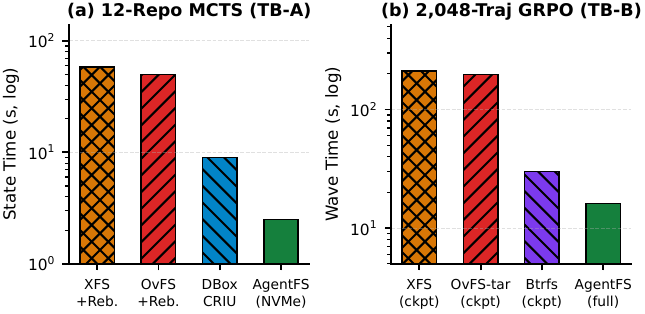}
  \caption{End-to-end agent state orchestration against strictly durable baselines: (a)~12-repo / 144-node live-KVM MCTS code repair state time on Testbed~A; (b)~2,048-trajectory GRPO RL wave ($64{\times}32$) on Testbed~B comparing \ourmethod's full wave (fan-out + ckpt + rollback + GC) against durable baseline checkpoint-only lower bounds.}
  \label{fig:e6-scale45}
\end{figure}

\paragraph{End-to-end MCTS code repair and cluster-scale GRPO RL (2,048 trajectories).}
\ourmethod cuts durable state-management overhead by 20.0$\times$ on live-KVM MCTS code repair ($<$3\% of campaign wall time) and 1.9--13.1$\times$ on 2,048-trajectory cluster GRPO RL rollouts (457k trajectories/h; Figure~\ref{fig:e6-scale45}).
Across 12 \texttt{SWE-rebench} repositories (144 live-KVM nodes, real \texttt{pytest}, 156 checkpoints, 96 backtracks; Figure~\ref{fig:e6-scale45}(a)), \ourmethod holds durable NVMe state time to 2.49\,s vs.\ 49.8\,s for OverlayFS-\texttt{tar}+reboot and 8.98\,s for durable DeltaBox CRIU, staying within 2.5\% of volatile \texttt{tmpfs} DeltaBox in end-to-end MCTS wall time (87.6 vs.\ 85.4\,s at $t_{\text{LLM}}=0$).
On Testbed~B (8 sharded pools), \ourmethod scales MCTS to 64 repos / 1,024 nodes in 5.36\,s and finishes a full 2,048-trajectory GRPO wave (2,112 active sandboxes; Figure~\ref{fig:e6-scale45}(b)) in 16.1\,s total (fan-out, durable checkpoint, rollback, and GC combined)---faster than durable Btrfs (30.1\,s), OverlayFS-\texttt{tar} (196.9\,s), or XFS reflink (210.7\,s) spend on checkpointing alone.
Sharing one version DAG and base-image pool across all lifecycle stages keeps state transitions below 0.8\%--8.1\% of 2-minute RL episodes; even at long LLM latencies ($t_{\text{LLM}} \ge 2.0$\,s), \ourmethod still trims 47.3\,s vs.\ \texttt{tar}+reboot while preserving crash durability.

\begin{figure}[t]
  \centering
  \includegraphics[width=\columnwidth]{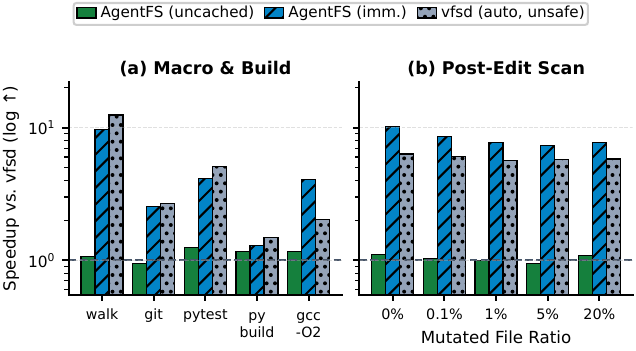}
  \caption{Steady-state live-KVM guest I/O performance normalized to uncached stock \texttt{virtiofsd}+OverlayFS ($1.0\times$ dashed line, Testbed~A): (a)~macro and build workloads; (b)~2,000-file metadata+read scan after mutating 0\%--20\% of files in place via CoW writes.}
  \label{fig:e5-steady}
\end{figure}

\paragraph{Steady-state guest execution and post-edit caching.}
Serving guests from \ourmethod's userspace daemon does not penalize normal execution (Figure~\ref{fig:e5-steady}).
Under strict uncached \texttt{virtiofs}, \ourmethod outperforms stock \texttt{virtiofsd}+OverlayFS by 1.07--1.25$\times$ on four of five macro/build workloads (\texttt{os.walk}, \texttt{pytest}, \texttt{compileall}, and \texttt{gcc -O2}; 0.95$\times$ on \texttt{git}) because in-memory \texttt{AGFSBIN1} lookups bypass host VFS \texttt{lstat} syscalls (Figure~\ref{fig:e5-steady}(a)).
Enabling split immutable-base caching accelerates read-heavy workloads by 3.3--9.7$\times$ and beats \texttt{virtiofsd --cache=auto} by 2.01$\times$ on \texttt{gcc -O2}. Here \texttt{virtiofsd --cache=auto} is rollback-unsafe because it caches mutable files and dentries inside the guest with non-zero timeouts, causing stale reads after host-side rollback, whereas \ourmethod caches only unmodified base inodes and forces direct I/O on mutable files (\S\ref{sec:design-hotswitch}).
Moreover, as agents mutate files in place (Figure~\ref{fig:e5-steady}(b)), \ourmethod retains 7.3--10.2$\times$ scan speedup across 0\%--20\% mutated files (170--213\,ms vs.\ 1,450--1,783\,ms uncached \texttt{virtiofsd}) and outperforms even \texttt{virtiofsd --cache=auto} (240--282\,ms) by 1.27--1.61$\times$, because unmodified base files remain guest-cached while mutated files resolve directly in memory without host OverlayFS traversal.

% ==============================================================================
% RELIABILITY AND RESOURCE OVERHEAD
% ==============================================================================
\subsection{Reliability and Overhead}\label{sec:eval-reliability}\label{sec:eval-e7}\label{sec:eval-e8}

\begin{figure}[t]
  \centering
  \includegraphics[width=\columnwidth]{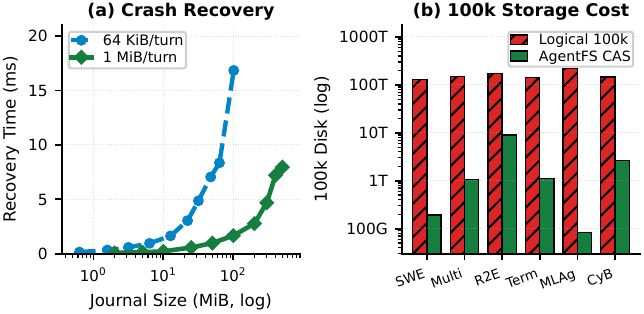}
  \caption{Crash recovery and cross-benchmark storage cost: (a)~cold crash recovery latency vs.\ uncompacted journal size across 64\,KiB and 1\,MiB turns (Testbed~A NVMe); (b)~100k-sandbox logical unpacked OCI volume vs.\ \ourmethod shared CAS disk footprint across all six agent domains.}
  \label{fig:e7-rel-cost}
\end{figure}

\paragraph{Crash consistency (\texttt{SIGKILL} harness) and online GC under load.}
\ourmethod survives 1,200 real-process \texttt{SIGKILL} crashes across x86\_64 (200 trials, Testbed~A) and ARM64 (1,000 trials, Testbed~B) with zero corruptions and zero recovery errors.
Our fault-injection harness kills live runtime daemons during active write-and-commit loops across both vulnerability windows---pre-\texttt{fdatasync} (torn journal tails) and post-\texttt{fdatasync}/pre-\texttt{AsyncPublisher} (sealed journal with unpublished JSON descriptors)---then restarts in recovery mode and verifies byte-for-byte SHA-256 identity of every committed file.
Across all 1,200 trials, all 1,114/1,114 post-\texttt{fdatasync} kills recovered every committed version byte-for-byte from the journal, while the remaining 86/1,200 pre-\texttt{fdatasync} torn-tail kills cleanly truncated and discarded uncommitted writes back to the prior sealed version with zero corruption.
Cold recovery scales linearly from 0.17\,ms (10 commits) to 12.0\,ms across 500\,MiB of uncompacted journal (Figure~\ref{fig:e7-rel-cost}(a)).
Note that the \texttt{SIGKILL} harness validates userspace daemon crash consistency (and \texttt{fsync(state\_dir)} on segment rotation in \S\ref{sec:design-journal} provides the directory-entry durability barrier for host power loss), whereas full block-layer reordering or power-cut emulation is outside the scope of this harness.
Under concurrent committing on both Testbed~B ($C=32\text{--}128$) and Testbed~A NVMe ($C=16\text{--}64$; Figure~\ref{fig:e2-conc}(c--d), stars), Online GC prunes up to 1,536 dead versions and unlinks 1\,GiB of dead branch segments with zero tail-latency inflation (281.7 $\rightarrow$ 279.6\,ms at $C=128$ on Testbed~B; 63.0 $\rightarrow$ 66.3\,ms at $C=64$ on Testbed~A; zero corrupt reads) because reachability snapshotting and segment unlinking run outside the datapath write lock (\S\ref{sec:gc}).

\begin{table}[t]
  \centering
  \footnotesize
  \caption{Per-module space, memory, and userspace datapath cost accounting for \ourmethod (Testbed~A NVMe; marginal RAM spans Testbed~B 2,112-VM and Testbed~A 65-VM pools).}
  \label{tab:e8-cost-accounting}
  \begin{tabular}{@{}ll@{}}
    \toprule
    \textbf{Cost Dimension} & \textbf{Measured \ourmethod Overhead} \\
    \midrule
    \texttt{AGFSBIN1} namespace (disk) & 9.0\,MiB (0.29\% of 3.04\,GiB rootfs) \\
    Shared immutable base (RAM) & 55.5\,MiB base + 0.47--1.38\,MiB/VM \\
    \texttt{SpareSegmentPool} (disk) & 8.0\,MiB/sandbox ($2{\times}4$\,MiB, reclaimed) \\
    Journal framing / descriptor & +0.08--1.26\% / 1.35\,KiB (async) \\
    \midrule
    Userspace lookup (\texttt{p50} / \texttt{p99}) & 0.10 / 0.12\,$\mu$s \\
    Userspace 4\,KiB read (\texttt{p50} / \texttt{p99}) & 0.53 / 0.63\,$\mu$s \\
    Userspace 4\,KiB CoW write & 3.54\,$\mu$s (+2.51\,$\mu$s over \texttt{pwrite}) \\
    \bottomrule
  \end{tabular}
\end{table}

\paragraph{Multi-dimensional cost accounting (storage, memory, and datapath).}
Figure~\ref{fig:e7-rel-cost}(b) and Table~\ref{tab:e8-cost-accounting} break down \ourmethod's overhead across storage, memory, and datapath latency.
Across all six 100k-sandbox benchmarks (128--220\,TiB logical unpacked volume), shared CAS deduplication cuts disk footprint by 19$\times$--2,680$\times$---from 82\,GiB on high-reuse \texttt{MLAgentBench} to 8.91\,TiB even on squashed \texttt{R2E-Gym}---while \texttt{AGFSBIN1} metadata adds just 0.29\% of rootfs size and journal framing adds +0.08--1.26\%.
In host RAM, sharing one immutable base table bounds marginal per-sandbox memory to 0.47\,MiB/VM across 2,112 active sandboxes on Testbed~B and 0.98--1.38\,MiB/VM at 65 sandboxes on Testbed~A ($>30.5\times$ reduction); \texttt{SpareSegmentPool} reserves 8.0\,MiB/sandbox on disk and is reclaimed on teardown.
On the userspace datapath, in-memory lookups (0.10\,$\mu$s) are $15.7\times$ faster than host \texttt{ext4 lstat}, 4\,KiB reads take 0.53\,$\mu$s, and 4\,KiB CoW writes add just +2.51\,$\mu$s over buffered \texttt{pwrite}---0.12\% of the $\sim$2\,ms NVMe \texttt{fdatasync} floor.

\section{Discussion and Limitations}\label{sec:discussion}

\paragraph{Userspace vs.\ in-kernel versioning trade-offs.}
In-kernel versioning filesystems such as \texttt{DeltaFS}~\cite{dong2026deltabox} avoid FUSE/\texttt{virtiofs} boundary crossings at the cost of maintaining out-of-tree kernel patches across kernel upgrades and architectures.
\ourmethod makes the complementary trade-off: implementing versioning, split-generation live rollback, and immutable-base caching purely in host userspace over upstream \texttt{virtiofs} allows a single binary to deploy unchanged across stock Linux~6.6 (\texttt{aarch64}) and Linux~7.0 (\texttt{x86\_64}) guests, both Cloud Hypervisor and QEMU/KVM, and arbitrary community OCI images, while using in-memory metadata tables and immutable-base caching to match steady-state guest performance.

\paragraph{External side effects.}
Like DeltaBox~\cite{dong2026deltabox} and VM snapshots, \ourmethod rolls back local sandbox filesystem and process memory state, whereas external side effects (e.g., outbound HTTP mutations or writes to remote databases) lie outside the sandbox boundary and require network egress proxying or application-level compensating transactions.

\paragraph{Large-memory cold process restoration.}
\ourmethod's hot path (in-VM CoW \texttt{fork()} + live hot-switch) restores multi-gigabyte processes in milliseconds because page tables remain copy-on-write in guest RAM.
For evicted or cross-host cold checkpoints with large anonymous heaps (e.g., $>1$\,GiB), serializing the entire heap into the sandbox state object can be replaced orthogonally with incremental CRIU soft-dirty or \texttt{userfaultfd} lazy-page images stored inside the same \ourmethod namespace and sealed under the same journal commit (with write-before-seal ordering if spilled to an out-of-band private extent, \S\ref{sec:design-journal})---combining lazy paging with \ourmethod's unified version DAG and unmodified-guest filesystem.

\section{Related Work}\label{sec:related}

\paragraph{Sandbox systems.}
Firecracker~\cite{agache2020firecracker} and Cloud Hypervisor~\cite{cloudhypervisor} provide lightweight VMs; Kata~\cite{kata} and Kuasar~\cite{kuasar} integrate them with container workflows, while gVisor~\cite{gvisor} interposes a userspace kernel.
SOCK~\cite{oakes2018sock} caches preinitialized containers; Sandman~\cite{yan2026sandman} and DSec~\cite{huang2026dsec} scale agent sandbox orchestration and environment delivery.
\ourmethod complements these isolation and provisioning mechanisms with a common filesystem representation across admission, execution, checkpointing, and rollback.

\paragraph{Sandbox checkpoint/restore.}
DMTCP~\cite{ansel2009dmtcp} checkpoints applications in userspace; CRIU~\cite{criu} restores Linux processes and kernel-visible resources; Groundhog~\cite{alzayat2023groundhog} isolates FaaS invocations by resetting to clean state.
SnowFlock~\cite{lagarcavilla2009snowflock} forks VMs; SEUSS~\cite{cadden2020seuss} reuses initialized unikernel snapshot stacks; Catalyzer~\cite{du2020catalyzer} bypasses initialization through restoration.
REAP~\cite{ustiugov2021reap} prefetches snapshot working sets; FaaSnap~\cite{ao2022faasnap} combines compact loading sets, region-specific mappings, and concurrent paging; Medes~\cite{saxena2022medes} deduplicates sandbox memory.
For agents, DeltaBox~\cite{dong2026deltabox} combines a kernel-patched change-based filesystem (DeltaFS) with process-state reuse (DeltaCR).
\ourmethod complements these mechanisms by unifying OCI admission, durable filesystem branches, and process-state references in one version graph over unmodified guests.

\paragraph{Image filesystems.}
Slacker~\cite{harter2016slacker}, Stargz~\cite{stargz}, and SOCI~\cite{soci_snapshotter} defer image transfer through lazy fetching; EROFS~\cite{gao2019erofs} and Nydus~\cite{nydus} provide compressed image access.
They reduce distribution and immutable-image costs; writable versioning and process restoration require additional mechanisms.
\ourmethod extends immutable-content separation across OCI admission, durable checkpoints, and rollback.

\section{Conclusion}\label{sec:conclusion}

We presented \ourmethod, a host-userspace sandbox filesystem that unifies image admission, durable versioning, coupled process state, live rollback, and reclamation for stateful AI agents over unmodified KVM MicroVMs.
Across production-scale live KVM evaluations, \ourmethod delivers 1.59--1,380$\times$ higher admission throughput, 1.3--73$\times$ faster durable snapshots, and 14.8--300$\times$ faster durable rollback than existing baselines while surviving 1,200/1,200 \texttt{SIGKILL} crashes without corruption, translating into 20$\times$ lower state-management overhead on coding-agent search (MCTS) and 1.9--13.1$\times$ faster cluster-scale GRPO RL rollouts.
More broadly, \ourmethod demonstrates that treating sandbox state transitions as first-class operations over a single versioned abstraction---without requiring out-of-tree guest kernel patches---removes storage bottlenecks from the critical path of GPU-backed agent training and inference, providing a portable and practical foundation for next-generation stateful AI-agent systems.

\bibliographystyle{plain}
\bibliography{main}
\end{document}